\documentclass[11pt,letterpaper]{amsart}
\usepackage[T1]{fontenc}
\usepackage{lmodern}
\usepackage{amsmath,amssymb,amsthm,mathtools}
\usepackage[top=1in,bottom=1.25in,left=1.25in,right=1.25in]{geometry}
\usepackage{parskip,booktabs,array}
\ifdefined\UseTaggingSocket
  \ifdefined\IfSocketExistsF
\IfSocketExistsF{tagsupport/struct/begin}{%
      \AddToHook{package/fancyvrb/before}{\let\StudioSavedTaggingSocket\UseTaggingSocket
        \let\UseTaggingSocket\StudioUndefinedSocket}%
      \AddToHook{package/fancyvrb/after}{\let\UseTaggingSocket\StudioSavedTaggingSocket}}
  \fi
\fi
\usepackage{xcolor,tikz,fancyvrb,graphicx,placeins}
\usetikzlibrary{arrows.meta,positioning}
\usepackage{hyperref}
\definecolor{inkblue}{HTML}{344D68}
\hypersetup{colorlinks=true,linkcolor=magenta!60!black,citecolor=blue!65!black,urlcolor=inkblue,
 pdftitle={Pentarnion Studio: symbolic and numerical computation with quaternions, octonions, Clifford algebras and user-defined algebras},
 pdfauthor={Alireza Poshtkohi and Susanne Pumpluen}}
\newcommand{\Quat}{\mathbb H}
\newcommand{\Studio}{Pentarnion Studio}

\numberwithin{equation}{section}
\newtagform{paper}{(Eq.\nobreakspace}{)}
\usetagform{paper}
\renewcommand{\eqref}[1]{\textup{\normalfont Eq.\nobreakspace\ref{#1}}}
\numberwithin{figure}{section}
\definecolor{StudioText}{HTML}{202830}
\definecolor{StudioKeyword}{HTML}{0000CC}
\definecolor{StudioBasis}{HTML}{006080}
\definecolor{StudioBuiltin}{HTML}{006666}
\definecolor{StudioNumber}{HTML}{7F007F}
\definecolor{StudioString}{HTML}{9C2020}
\definecolor{StudioComment}{HTML}{008000}
\definecolor{StudioOperator}{HTML}{404040}

\ExplSyntaxOn
\prop_new:N \g_studio_word_style_prop
\cs_new_protected:Npn \studio_words:nn #1#2
  {
    \clist_map_inline:nn {#2}
      { \prop_gput:Nnn \g_studio_word_style_prop {##1} {#1} }
  }
\studio_words:nn {\color{StudioKeyword}\bfseries}
  {algebra,break,element,for,function,if,integer,matrix,native,ode,options,real,record,
   return,solution,symbolic,symbolic_element,symbolic_matrix,syms,true,use_algebra,while}
\studio_words:nn {\color{StudioBuiltin}}
  {acos,assert,builtin_algebra,coeff,conj,cos,exp,import_algebra,jacobian,linspace,log,mathdisplay,norm2,odesolve,
   pdeflux,pdeimplicit,pdesolve,pdesolve2,plot,sin,sqrt,symcode,symcomponents,symdiff,symexact,symexactmatrix,symexpand,
   symfromcomponents,symjacobian,symode,symsolve,symstructure,symzero,transpose,zeros}
\studio_words:nn {\color{StudioBasis}\bfseries} {i,j,k}

\regex_const:Nn \c_studio_tokens_regex
  {
      "(?: \\ . | [^"\\] )* "
    | \x25 .*
    | (?: [0-9]+ (?: \. [0-9]* )? | \. [0-9]+ ) (?: [eE] [+\-]? [0-9]+ )?
    | \. [a-zA-Z_] [a-zA-Z_0-9]*
    | [a-zA-Z_] [a-zA-Z_0-9]*
    | \s+ | .
  }
\seq_new:N \l_studio_tokens_seq
\tl_new:N  \l_studio_style_tl
\cs_new_protected:Npn \studio_print_token:n #1
  {
    \regex_match:nnTF {\A\.[a-zA-Z_]} {#1}
      { {\color{StudioOperator}.}{\color{StudioText}\str_tail:n {#1}} }
      {
        \regex_match:nnTF {\A\s+\Z} {#1}
          { \prg_replicate:nn {\str_count:n {#1}} {\ } }
          {
            \group_begin:
            \prop_get:NnNTF \g_studio_word_style_prop {#1} \l_studio_style_tl
              { \tl_use:N \l_studio_style_tl }
              {
                \regex_match:nnTF {\A[a-zA-Z_]} {#1} {\color{StudioText}}
                  {
                    \regex_match:nnTF {\A(?:[0-9]|\.[0-9])} {#1} {\color{StudioNumber}}
                      {
                        \str_case_e:nnF {\str_head:n {#1}}
                          { {"}{\color{StudioString}} {\c_percent_str}{\color{StudioComment}} }
                          {\color{StudioOperator}}
                      }
                  }
              }
            #1
            \group_end:
          }
      }
  }
\cs_new_protected:Npn \studio_format:n #1
  {
    \regex_extract_all:NnN \c_studio_tokens_regex {#1} \l_studio_tokens_seq
    \seq_map_function:NN \l_studio_tokens_seq \studio_print_token:n
  }
\cs_new_protected:Npn \StudioFormat #1
  { \exp_args:Ne \studio_format:n {\tl_to_str:n {#1}} }
\ExplSyntaxOff

\newcommand{\code}[1]{{\ttfamily\StudioFormat{#1}}}
\newsavebox{\StudioCodeLineBox}
\newcommand{\StudioCodeLine}[1]{%
  \sbox{\StudioCodeLineBox}{\StudioFormat{#1}}%
  \ifdim\wd\StudioCodeLineBox>\linewidth
    \parbox[t]{\linewidth}{%
      \raggedright
      \hyphenpenalty=10000\relax
      \exhyphenpenalty=10000\relax
      \hangindent=2em\relax
      \hangafter=1\relax
      \strut\StudioFormat{#1}\strut}%
  \else
    \usebox{\StudioCodeLineBox}%
  \fi}
\DefineVerbatimEnvironment{StudioCode}{Verbatim}{
  fontsize=\footnotesize,samepage=true,frame=lines,framerule=0.35pt,framesep=3pt,
  rulecolor=\color{inkblue!60},
  formatcom=}
\begin{document}
\title[Pentarnion Studio]{Pentarnion Studio: symbolic and numerical computation with quaternions, octonions, Clifford algebras and user-defined algebras}
\author{Alireza Poshtkohi}
\address{School of Physics, Engineering and Computer Science, University of Hertfordshire, Hatfield, Hertfordshire AL10 9AB, United Kingdom}
\email{a.poshtkohi@herts.ac.uk}
\author{Susanne Pumpl\"un}
\address{School of Mathematical Sciences, University of Nottingham, Nottingham NG7 2RD, United Kingdom}
\email{Susanne.Pumpluen@nottingham.ac.uk}
\date{\today}

\begin{abstract}
Computations in real algebras, e.g.\ in Hamilton's quaternions, range from symbolic equation solving and geometric transformations to the numerical solution of ordinary and partial differential equations. A common challenge is to preserve the multiplication law of the algebra across these tasks.

We introduce Pentarnion Studio (Studio), an open-source scientific computing environment with its own typed programming language, in which finite-dimensional real algebras are first-class objects.
Researchers can select a built-in algebra, e.g.\ the quaternion, octonion or Clifford algebras, or supply Pentarnion Studio with the multiplication table of their own algebra.
The algebra may be noncommutative and nonassociative and can have dimension up to 64.
Studio then uses the algebra definition to derive symbolic coordinate equations and Jacobians, generate and compile C++20 code for supported model functions, and visualise results in the declared basis.
We demonstrate Studio's capabilities by solving left and right multiplication equations exactly, visualising rotations by quaternion conjugation, and comparing a quaternion-valued trajectory with an analytic solution verified by exact symbolic computation. We also illustrate the effect of bracketing on octonion-valued differential equations and study Clifford-algebra Maxwell waves in one and two spatial dimensions.
\end{abstract}
\maketitle

\section{Introduction}\label{sec:intro}

A finite-dimensional real algebra like Hamilton's quaternion algebra or
a Clifford algebra naturally gives a compact way to write a vector field.
An integrator needs the components of that field in a chosen basis of
that algebra, and an implicit method may also need its Jacobian.
Both calculations depend on the algebra's multiplication law.
Interchanging two factors can change a product in a noncommutative
algebra, and changing the brackets can change it in a nonassociative
algebra.

How can a numerical solver thus work in real coordinates and still
evaluate something like an algebra-valued differential equation with
its products in the order and grouping specified by the modeller's
choice of algebra?

For instance, let $E$ be the two-dimensional real algebra with basis
$e_0,e_1$ and multiplication given by $e_0e_0=e_1$, $e_1e_0=e_0$ and
$e_0e_1=e_1e_1=0$. For $p=xe_0+ye_1$ we obtain $pe_0=ye_0+xe_1$, so
\begin{equation}\label{eq:maps}
 (pe_0)e_0=p,\qquad p(e_0e_0)=0.
\end{equation}
Taking these maps as vector fields with the same nonzero initial
value $p(0)=p_0$, the equation $\dot p=(pe_0)e_0$ has the exact solution
$p(t)=e^t p_0$, while $\dot p=p(e_0e_0)$ has the stationary solution
$p(t)=p_0$. The corresponding Jacobians, the $2\times2$ identity and zero
matrices, give exact checks on the derivative supplied to a solver.

Pentarnion Studio treats the algebra as a first-class object.
A researcher can select a built-in algebra, such as Hamilton's
quaternions, or supply an ordered basis and a multiplication table.
Each element carries a reference to its algebra definition, so that
several algebras can coexist in a script and Studio can check the
operands of each product.
Studio can then derive both coordinate maps and differentiate them
symbolically from the multiplication table. For supported ODE and PDE
models, the compiler translates the checked expressions into native
functions that the numerical solvers call. Returned fields retain
their basis labels, so a researcher can select the coefficient of
a particular basis element for a plot.

GAP and SageMath construct algebras from structure constants~\cite{gap,sage}.
QTFM provides quaternion and octonion arithmetic in MATLAB~\cite{qtfm},
and ganja.js combines custom multiplication tables with geometric
visualisation~\cite{ganja}.
On the differential-equation side, Julia's SciML ecosystem supports
quaternion-valued integration~\cite{sciml}, and BifurcationKit continues
equilibria and periodic orbits~\cite{bifkit}. The Unified Form Language
represents weak forms of PDEs as symbolic expressions that can be
differentiated for finite-element calculations~\cite{ufl}.
The focus here is how one algebra declaration governs the exact
products, symbolic derivatives and compiled numerical functions
used in the same model.

Our examples range from rotating a vector by quaternion conjugation
in Section~\ref{sec:rotor-geometry} to computing the flux of
a Maxwell--Kerr wave by Clifford multiplication
in Section~\ref{sec:wave-1d}. As a nonassociative example, we model
the direction of motion expressed using octonions
in Section~\ref{sec:octonion-ode}.

Section~\ref{sec:language} describes the language, symbolic evaluator
and native execution. Section~\ref{sec:algebra-computations} illustrates
exact left and right solves and a quaternion rotation.
Section~\ref{sec:odes} checks algebra-valued ODEs against reference
solutions. Section~\ref{sec:pde} develops the Clifford wave models in one
and two spatial dimensions.
The Code availability statement provides access to the Studio projects
for the worked examples and instructions for generating supplementary movies.

\section{Software architecture, algebra-aware compilation and native execution}\label{sec:language}
\begingroup
\hypersetup{linkcolor=inkblue,citecolor=inkblue,urlcolor=inkblue}

An algebra-valued model has a natural description in terms of elements and their
products. To inspect the model symbolically, a researcher may want an explicit formula
for each coefficient in a chosen basis. To simulate the same model, a solver needs a
function that evaluates the model at each new state. \Studio{} derives both
calculations from the algebra declaration and the expression as written.

Studio is implemented in C++20. A researcher writes a model in the Pentarnion
language. For supported models, Studio generates and compiles C++20 functions
for numerical evaluation.

\subsection{Writing and executing a Studio program}

A researcher can develop a calculation as a script in the project editor, enter an
expression in the Command Window, or evaluate successive expressions in a worksheet.

These inputs use the same parser and type checker (Figure~\ref{fig:architecture}). Studio uses the
Qt toolkit to bring the editor, worksheets and figure views together in the desktop
application. A saved script can also be checked or run from the command line. The
program \texttt{penta-check} analyses its source and reports diagnostics, while
\texttt{penta-run} executes it using the same type rules and scientific routines as
the desktop application.

\begin{figure}[!htbp]
\centering
\includegraphics[width=\linewidth]{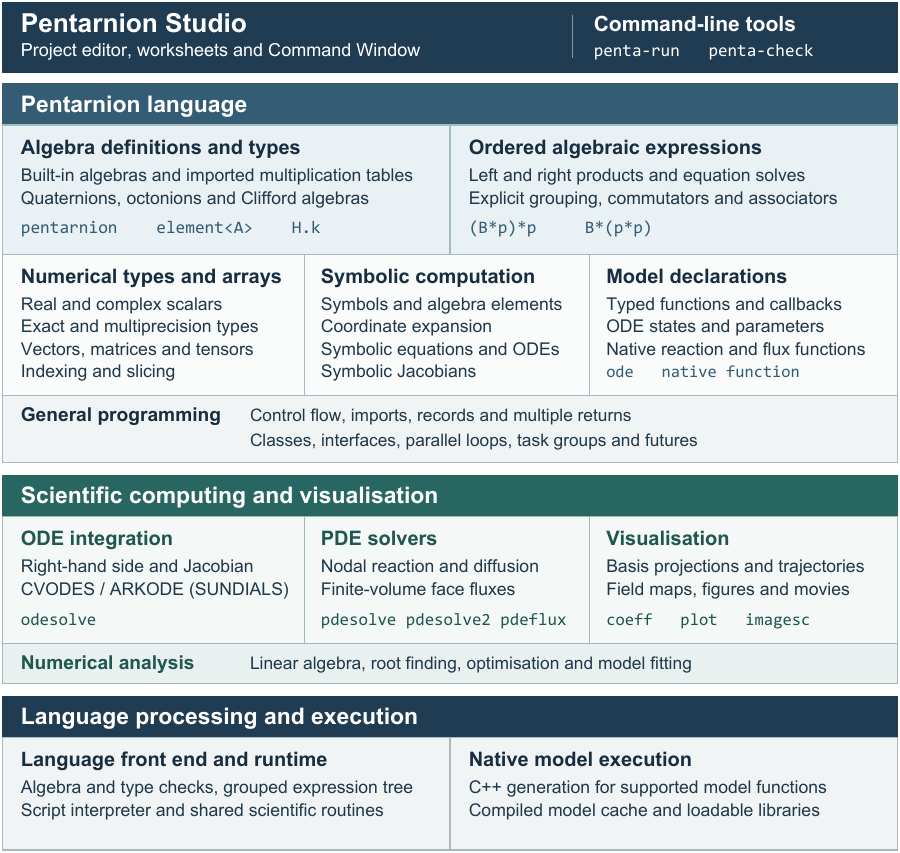}
\caption{Architecture of Pentarnion Studio. The desktop and command-line tools
share the Pentarnion language. Its algebra definitions and checked expressions
supply the interpreter, symbolic evaluator and native model compiler. The numerical
drivers use compiled model functions to evolve states and fields whose basis
components can then be selected for visualisation.}
\label{fig:architecture}
\end{figure}

The parser reads the program and records the operations and their grouping.
In \code{B*(p*p)}, the right factor is \code{p*p}; in \code{(B*p)*p},
the left factor is \code{B*p}. Studio keeps this distinction when checking
and evaluating the expression. The checker verifies names, types, algebra
definitions and array dimensions. An ODE declaration also records its time
variable, states, parameters and right-hand sides in the declared order.

After checking, the interpreter executes the script, including its control
flow, imports, solver calls and plotting requests. Worksheet cells share
a session, so definitions can be used in later cells.

\FloatBarrier

\subsection{Algebra definitions and the semantics of expressions}
To interpret a column of $d$ real numbers as an algebra element, Studio needs the real
algebra $A$, which must be given by its multiplication table for an ordered basis
$e_1,\dots, e_d$.

The multiplication table consists of the real \emph{structure constants} $c_{ij}^k$
defined by
\[
 e_ie_j=\sum_{k=1}^d c_{ij}^{k}e_k,\qquad i,j=1,\dots,d.
\]
For $x=\sum_i x_i e_i, y=\sum_j y_j e_j \in A$, the coefficient of $e_k$ in the
algebra product $xy$ is then given by
\begin{equation}\label{eq:product}
 (xy)_k=\sum_{i,j=1}^{d}c_{ij}^{k}x_i y_j .
\end{equation}
Note that the order of the lower indices matters whenever $A$ is not commutative: the
coefficient of $e_k$ in $yx$ is given by $\sum_{i,j}c_{ji}^{k}x_iy_j$.

A change of basis for fixed $A$ can change both the coordinates and the structure
constants. Hence a column of coordinates has a meaning only together with the algebra
and its ordered basis.

Studio therefore pairs the coordinates of a value of type \code{element<A>} with a
reference to the definition of $A$.
This definition is fixed once created and records the ordered
basis, coefficient domain and nonzero structure constants, together with a
unit, conjugation or metric when supplied.
A script can use several algebras of the same dimension.
Studio checks the algebra definitions of operands and typed
function arguments, distinguishing algebras even when their dimensions agree.
A qualified name such as \code{H.k} selects a basis element of the named algebra.

\eqref{eq:product} holds in every algebra. For an imported algebra or a Clifford
algebra, Studio evaluates \eqref{eq:product} by summing over the nonzero structure
constants stored in the definition of $A$.

For example, the built-in definition of $\mathrm{Cl}(2,1)$ gives $e_1^2=e_2^2=1$,
$e_3^2=-1$, and anticommuting distinct generators.

For the quaternions and the octonions, Studio instead uses specialised
routines that implement the product directly.

A researcher can supply a multiplication table as a JSON definition or provide
numerical product entries in CSV or XLSX together with their metadata. The importer
accepts dimensions up to 64. For tables over $\mathbb{Q}$ or $\mathbb{Q}(\sqrt{2})$ it
retains the exact coefficients alongside their numerical values. Real scalar
multiplication acts on the coordinate column even when the algebra has no unit, as
in~\eqref{eq:maps}. Conjugation and a norm induced by a supplied metric use the maps
in the definition. The Euclidean norm of the coordinate column is available
independently.

The same table also determines which identities a calculation may use. Studio records
whether a property such as associativity has been proved exactly, tested numerically
or declared by the user. An explicit symbolic rewrite that requires associativity or
commutativity can check the exact evidence for that identity. In evaluating a product
as written, Studio follows its grouping, since
different placements of brackets in a product can give different results.

\subsection{Symbolic evaluation and the coordinate model}\label{sec:exact}
\eqref{eq:product} can be evaluated with symbolic coordinates. The symbolic runtime
builds a scalar expression for each coefficient of $xy$ and retains the algebra
definition for the next product. It also retains the
shape of the result, its symbols and any conditions on their values. Exact table
entries contribute exact expressions. If a contributing entry is given in floating
point, the runtime marks the result as approximate. Once the product has been expanded
in its specified order, the symbolic module can simplify and differentiate the scalar
expressions.

Fixing one factor makes the product a linear map in the other. For an element $a\in A$,
the left and right multiplication maps $L_a,R_a:A\to A$, $L_a x=ax$ and $R_a x=xa$,
have entries
\[
 (L_a)_{kj}=\sum_i c_{ij}^{k}a_i,\qquad
 (R_a)_{ki}=\sum_j c_{ij}^{k}a_j .
\]
Studio therefore uses $L_a$ to solve $ax=b$ and $R_a$ to solve $xa=b$. The two maps
can have different images and kernels. For a rational table and exact rational inputs,
the solver returns a particular solution and a basis for the kernel when the system is
consistent. Otherwise it returns a row that annihilates the matrix and has nonzero
pairing with $b$, certifying inconsistency. The returned record makes the solution
coefficients or the certificate available to subsequent calculations.

For an ODE declaration, \code{symode} assigns one scalar symbol to each coordinate of
every state and parameter, then evaluates the declared right-hand sides in those
symbols. It can also take symbolic right-hand sides, an ordered list of state
coordinates and a time variable directly. The resulting coordinate model fixes the
rows and columns of the state Jacobian. In the matrix returned by \code{symjacobian},
each row contains the partial derivatives of one right-hand-side component with
respect to the state coordinates in their recorded order. For the two bracketings
in~\eqref{eq:maps} for our two-dimensional real example algebra $E$, the respective
fields are $p$ and $0$, with Jacobians $I_2$ and $0$. Their solutions from $p_0$ are
$e^t p_0$ and $p_0$, respectively.

The researcher can inspect these equations as typeset mathematics or use
\code{symcode} to emit a scalar ODE declaration in the Studio language. Studio checks
the generated declaration before returning it. For supported real coordinate models,
\code{symsolve} binds the parameter values and passes the equations to the ODE driver.
The native compiler can also work directly from the original typed model.

\subsection{Native code generation and automatic differentiation}\label{sec:architecture}
During an integration the solver evaluates the same model at many different states.
Studio compiles the supported model body for these repeated calls. The script that
supplies the initial data, invokes the solver and plots the results continues to run
in the interpreter. Figure~\ref{fig:native-execution} follows a quaternion ODE through
these steps. In \code{ode rotation(t, element<H> q; real omega)}, the declaration
identifies $q$ as a quaternion state and $\omega$ as a real parameter. The expression
\code{H.k*q} instructs the compiler to multiply $q$ on the left by the quaternion
basis element $k$.

\begin{figure}[!htbp]
\centering
\includegraphics[width=\linewidth]{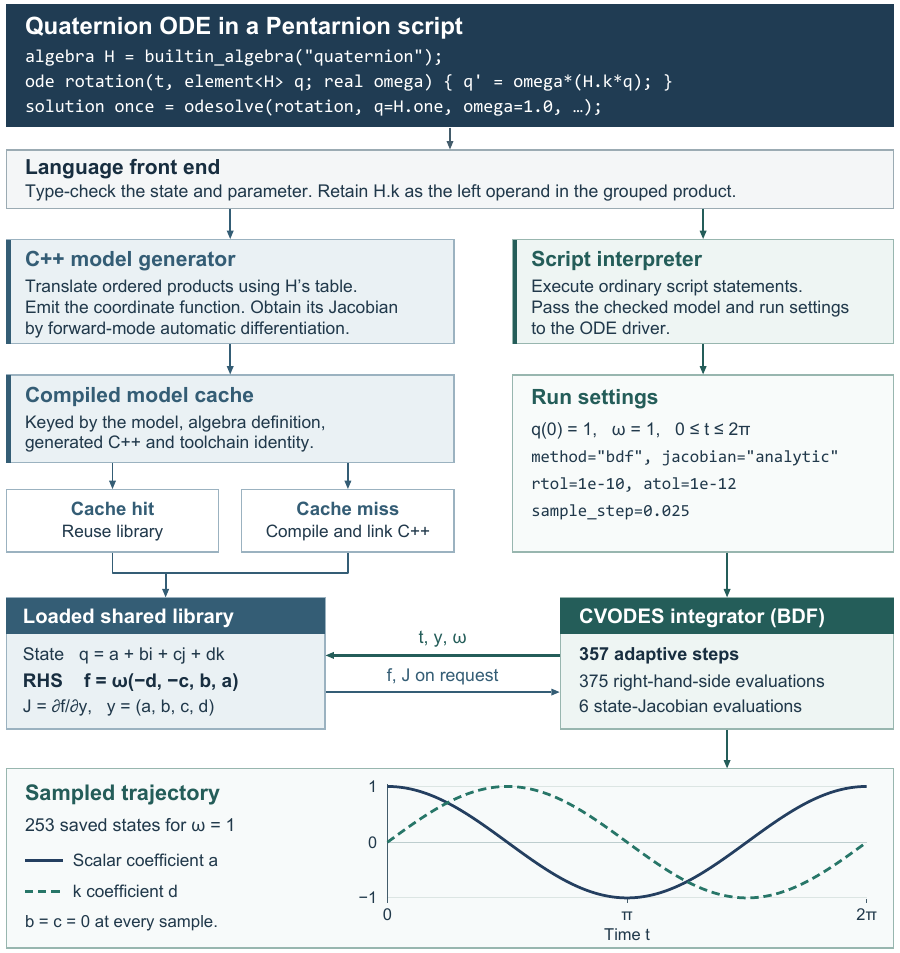}
\caption{Native execution of a quaternion ODE. Studio generates C++20 source for the
checked model, then builds or reuses a shared library. The interpreter passes the run
settings to the ODE driver. During integration the driver calls the library with the
current time, state and parameters to obtain the right-hand side and, when requested,
its state Jacobian. The plotted coefficients are taken from the sampled trajectory.}
\label{fig:native-execution}
\end{figure}

For an algebra-valued expression, the generated code evaluates the coordinate
sums in \eqref{eq:product} using the declared multiplication law. Nested
products retain the factor order and brackets recorded in the source.

For example, if $q=a+bi+cj+dk \in \mathbb H$, then the four coefficients of
$\omega kq$ are $\omega(-d,-c,b,a)$ in the ordered basis $(1,i,j,k)$ of $\mathbb H$.
If the declared states have $d_1,\ldots,d_m$ real coefficients, the solver
evolves a vector of $N=\sum_{s=1}^m d_s$ real coordinates. Each state's
coefficients retain their declared basis order, and parameter values
are stored separately.

A solver can also request the state Jacobian.
The generated evaluator propagates derivatives through
each operation using the chain and product rules. This procedure is called
forward-mode automatic differentiation.
For algebra-valued intermediate quantities $u$ and $v$ that depend on the real
state vector $y$, differentiation in a direction $h$ gives
\begin{equation}\label{eq:jac}
 D(uv)(y)[h]=\bigl(Du(y)[h]\bigr)v(y)+u(y)\bigl(Dv(y)[h]\bigr).
\end{equation}
Each differentiated factor retains its place in the product. For fixed $C\in A$,
consider $F(p)=(Cp)p$ and $G(p)=C(pp)$. Their derivatives are
\[
 DF(p)[h]=(Ch)p+(Cp)h,\qquad DG(p)[h]=C(hp+ph).
\]
These expressions can differ in a nonassociative algebra. Taking $h$ in each
coordinate direction gives the columns of the real Jacobian at fixed time and
parameters.

A request for the field alone skips the derivative calculation. In the quaternion
example, the exact solution from $q(0)=1$ is $q(t)=\cos(\omega t)+k\sin(\omega t)$,
and the state Jacobian is $\omega L_k$, where $L_k$ represents left multiplication by
$k$. These give independent checks on the trajectory and derivative when the backward
differentiation formula (BDF) integrator is run at $\omega=1$ and $2$.

The same coordinate representation lets a \code{native function} supply
algebra-valued residuals to root-finding and least-squares routines, or a
map for fixed-point iteration.

Studio compiles the generated C++20 source into a shared library, a compiled
module that the numerical solver can call. The same compiled model can be
reused with different initial conditions, parameter values and sampling
times. Changes to the algebra definition or the expression are checked
before reuse and can require recompilation.

\subsection{ODE and PDE solver interfaces}

For an ODE, \code{odesolve} supplies the declared model, initial state,
parameter values, tolerances and method to SUNDIALS~\cite{sundials}.
CVODES provides Adams and backward differentiation methods, while ARKODE
provides explicit and diagonally implicit Runge--Kutta methods. The compiled
function evaluates the right-hand side and, when needed, its state Jacobian.
The integrator adjusts its internal step sizes, and the driver samples
the solution at the requested output times.

For reaction--diffusion problems, \code{pdesolve} and \code{pdesolve2}
combine a compiled local reaction function with diffusion in one and two
spatial dimensions for real-valued fields. The \code{pdeimplicit} interface
supports coupled algebra-valued fields and uses their local reaction
Jacobians in an implicit time step. With an algebra-valued diffusivity
$a$, left or right multiplication is represented by $L_a$ or $R_a$,
respectively.

For a conservation law, the model supplies the physical flux normal to a cell face. In
a call to \code{pdeflux}, the flux function receives the time, face position, normal,
conserved fields and model parameters. The checker matches each returned flux to its
field by type and algebra. On a periodic uniform grid in one or two dimensions, the
driver evaluates the normal flux $F_n$ on the states $U^-$ and $U^+$ on either side of
a face. With a supplied characteristic speed bound $\alpha$, the driver forms the
Rusanov flux~\cite{rusanov},
which averages the two physical fluxes and adds a
dissipative correction,
\[
 \widehat F_n=\tfrac12\bigl(F_n(U^-)+F_n(U^+)\bigr)
                 -\tfrac{\alpha}{2}(U^+-U^-).
\]

This flux enters the two neighbouring cell balances with opposite signs.
The second-order method reconstructs values at each face from nearby cell
averages, limits their slopes to control spurious oscillations, and advances
in time using a two-stage Runge--Kutta method. These operations act on the
real coefficients in the declared basis and require no ordering of the
algebra elements.

\subsection{Results and visualisation}

Solutions retain their state names, algebra definitions and ordered basis
labels. For a spatial field, the runtime provides a coefficient array for
each field, so the researcher can select a component over space or time and
compute quantities such as deviations from a spatial mean. The same sampled
solution can supply trajectories, field maps, surfaces and movies. In batch
mode, \texttt{penta-run} can export supported figures as PNG, SVG or PDF,
while symbolic expressions can be displayed as typeset mathematics in a
worksheet.

\FloatBarrier
\endgroup

\section{Symbolic and numerical computation in a declared algebra}\label{sec:algebra-computations}
\begingroup
\hypersetup{linkcolor=inkblue,citecolor=inkblue,urlcolor=inkblue}
\colorlet{StudioString}{StudioText}

We use two computations to show how the choice of algebra enters a Studio
program. In the first, the multiplication table determines whether an
equation has a solution. In the second, a quaternion product determines the
coordinates plotted for a spatial rotation.

\subsection{Exact left and right multiplication solves in a user-defined algebra}\label{sec:ordered-solves}

Let $A$ be the three-dimensional real algebra with ordered basis $(1,u,v)$,
unit $1$, and defining products $uv=v$, $u^2=vu=v^2=0$. Its structure
constants and the input coordinates used below are rational, so Studio can
solve the resulting linear systems using exact rational arithmetic without
rounding errors. We solve $ux=v/3$ and $xu=v/3$ separately. Writing
$x=a+bu+cv$ gives
\begin{equation}\label{eq:sided}
 ux=au+cv,\qquad xu=au.
\end{equation}
The map $L_u\colon x\mapsto ux$ has image
$\operatorname{span}\{u,v\}$ and kernel $\mathbb{R}u$. Thus the solutions
of $ux=v/3$ are exactly the elements $x=v/3+bu$, $b\in\mathbb{R}$.
For right multiplication, every $xu=au$ has zero $v$ coefficient. The
right-hand side $v/3$ has $v$ coefficient $1/3$, so $xu=v/3$ has no solution.

We import the rational multiplication table and construct $u$ and $v/3$
from their coordinates in the basis $(1,u,v)$. Both exact solves use these
same inputs.
\begin{StudioCode}
algebra A = import_algebra("ordered-product-table.json");
symbolic_element u = symfromcomponents(symexactmatrix("[0;1;0]"), A);
symbolic_element b = symfromcomponents(symexactmatrix("[0;0;1/3]"), A);
record left  = symstructure("solve_left", A, options(multiplier=u, rhs=b));
record right = symstructure("solve_right", A, options(multiplier=u, rhs=b));
\end{StudioCode}
For left multiplication, Studio returns the particular solution
$(0,0,\tfrac13)^{\mathsf T}$ and the nullspace basis vector
$(0,1,0)^{\mathsf T}$. Left multiplication by $u$ sends the first to $v/3$
and the second to zero. For right multiplication $R_u\colon x\mapsto xu$,
the returned witness is the row $w=(0,0,1)$ that extracts the $v$
coefficient. It satisfies $wR_u=0$ but
$w(0,0,\tfrac13)^{\mathsf T}=\tfrac13$. The script verifies both products
and both witness identities using exact arithmetic.

\subsection{Quaternion rotation and coordinate visualisation}\label{sec:rotor-geometry}

Let $\Quat$ be Hamilton's quaternion algebra with ordered canonical basis
$(1,i,j,k)$. We identify $\mathbb{R}^3$ with the subspace
$\langle i,j,k\rangle$ of pure quaternions. For a unit quaternion $r$,
the map $x\mapsto(rx)\bar r$ is a rotation of this space. Here,
$\overline{(\cdot)}\colon\mathbb H\to\mathbb H$,
$q=a+bi+cj+dk\mapsto\bar q=a-bi-cj-dk$, denotes the canonical quaternion
conjugation. With $r(\theta)=\cos(\theta/2)+k\sin(\theta/2)$, the rotation
is through angle $\theta$ about the positive $k$ axis. Applying it to $i$
gives
\begin{equation}\label{eq:rotormap}
 d(\theta)=\bigl(r(\theta)i\bigr)\overline{r(\theta)}
          =i\cos\theta+j\sin\theta.
\end{equation}
The cross term has positive sign because $ki=j$ and $ik=-j$. In particular
$d(\pi/2)=j$ and $d(2\pi)=i$.

\begin{figure}[!htbp]
\centering
\includegraphics[width=0.91\linewidth]{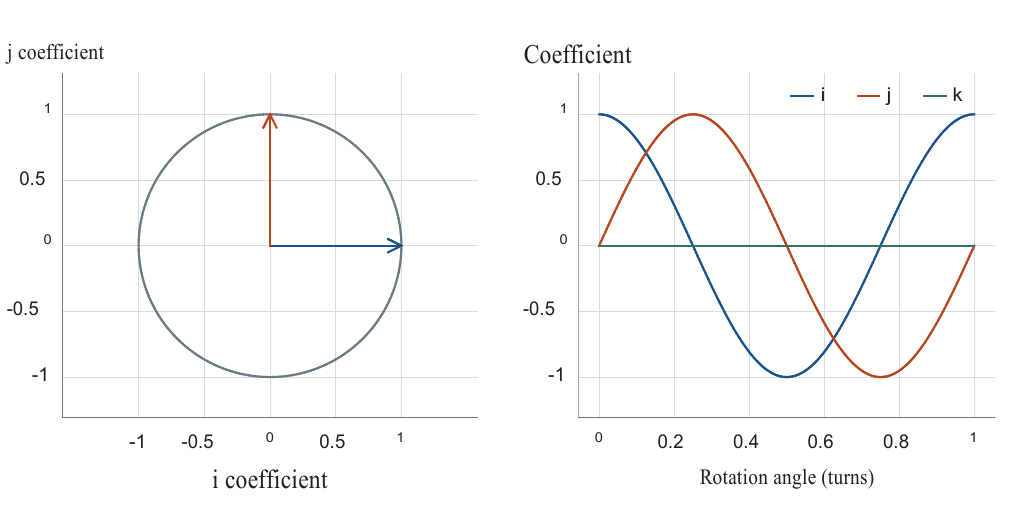}
\caption{Rotation of $i$ about $k$ by quaternion conjugation. The left panel
shows the computed direction in the $(i,j)$ plane, with arrows at
$\theta=0$ and $\theta=\pi/2$. The right panel shows the $i$, $j$ and $k$
coefficients as functions of angle over one turn. Both panels use the
coordinates of the evaluated quaternion products.}\label{fig:rotor-geometry}
\end{figure}

The script represents the rotor and direction by \code{element<H>} and
obtains $\bar r$ with \code{conj(r)}. Since $\Quat$ is associative, the
parentheses in $(ri)\bar r$ could be omitted. We keep them to reflect the
grouping used in the script. Each row of \code{samples} stores the angle
followed by the four coefficients in the canonical ordered basis
$(1,i,j,k)$. Thus \code{coeff(v,0)} selects the scalar part, while plotting
columns three and four traces the image of $i$ in the $(i,j)$ plane.
\begin{StudioCode}[samepage=true]
algebra H = builtin_algebra("quaternion");
real pi_value = acos(-1);
integer quarter_intervals = 60;
integer intervals = 4*quarter_intervals;
matrix samples = zeros(intervals + 1, 5);
for (n = 1:intervals+1) {
    real theta = 2*pi_value*((n-1)/intervals);
    element<H> r = cos(theta/2) + sin(theta/2)*H.k;
    element<H> v = (r*H.i)*conj(r);
    samples(n,1) = theta;
    for (c = 0:3) { samples(n,c+2) = coeff(v,c); }
}
plot(samples(:,3), samples(:,4));
\end{StudioCode}
Figure~\ref{fig:rotor-geometry} shows 241 equally spaced angles including
both endpoints. At the quarter turn the $i$ coefficient was zero and the
$j$ coefficient differed from one by $2.22\times10^{-16}$. The scalar and
$k$ coefficients were zero at every sample. Over the full turn, the maximum
Euclidean error of the four coefficients relative to
$(0,\cos\theta,\sin\theta,0)$ was $2.30\times10^{-16}$.

\endgroup

\section{Algebra-valued ordinary differential equations}\label{sec:odes}
We verify an exact solution of a quaternion equation in
Hamilton's quaternions $\mathbb H$ and compare it with numerical
integrations, then examine how the placement of brackets changes the
equations in the octonion example.

\subsection{A quaternion cubic with a trigonometric solution}\label{sec:quaternion-odes}

In this subsection, we work in Hamilton's quaternion algebra
$\mathbb H$ with canonical ordered basis $(1,i,j,k)$.
We write the state as $q=q_0+q_i i+q_j j+q_k k$ in $\mathbb H$, with $i^2=j^2=k^2=ijk=-1$.
The coefficients of the cubic polynomial below multiply
$q$ and its powers on the left. The exact reference solution and its
symbolic verification are given below.

Consider
\begin{equation}\label{eq:qbench-cubic}
 \dot q=A+Bq+Cq^2+Dq^3,\qquad
 q(0)=\tfrac{11}{3}i+\tfrac{8}{15}j-\tfrac{37}{30}k.
\end{equation}
Here $A,B,C,D\in\mathbb H$ are constant quaternion coefficients.
The following declarations give all four coefficients. The type
\code{element<H>} specifies Hamilton's multiplication for the units
on the right-hand side of each declaration. The parameters after the semicolon in
the equation declaration are held constant during the integration.
\begin{StudioCode}
algebra H = builtin_algebra("quaternion");
element<H> A = (3025 - 3035*i - 453*j + 821*k)/180;
element<H> B = (530 + 830*i + 402*j + 436*k)/180;
element<H> C = (140 - 220*i - 36*j + 52*k)/180;
element<H> D = (40 + 40*i + 24*j + 32*k)/180;
element<H> initial = (11/3)*i + (8/15)*j - (37/30)*k;

native ode cubic(t, element<H> q; element<H> A, element<H> B, element<H> C, element<H> D) {
    q' = A + B*q + C*(q*q) + D*((q*q)*q);
}
\end{StudioCode}

For these coefficients, let
\[
\begin{aligned}
 h&=2+\cos t-\sin t,&
 X&=\frac72+\frac{1}{2h},\\
 Y&=\sin t-\frac12-\frac{1}{2h},&
 Z&=-\cos t-\frac{\cos t+\sin t}{2h}.
\end{aligned}
\]
The exact solution is
\begin{equation}\label{eq:qbench-trig-exact}
 Q(t)=X i+\frac{3Y-4Z}{5}j+\frac{4Y+3Z}{5}k.
\end{equation}
Since $h\geq2-\sqrt{2}>0$, this expression is defined for all real $t$.
For the symbolic calculation, the verification script constructs
$A,B,C,D$ as exact symbolic quaternions using \code{symexactmatrix}
and \code{symfromcomponents}. With these coefficients and the same
algebra \code{H}, the following excerpt constructs $Q$, differentiates
its coordinates and checks the four components of the residual
$Q'-(A+BQ+CQ^2+DQ^3)$.
\par
\begin{StudioCode}
syms t real;
symbolic h = 2+cos(t)-sin(t);
symbolic X = symexact("7/2")+1/(2*h);
symbolic Y = sin(t)-symexact("1/2")-1/(2*h);
symbolic Z = -cos(t)-(cos(t)+sin(t))/(2*h);
symbolic_element Q = symfromcomponents([0;X;(3*Y-4*Z)/5;(4*Y+3*Z)/5],H);
symbolic_matrix coordinates = symcomponents(Q);
symbolic_element dQ = symfromcomponents(symdiff(coordinates,t),H);
symbolic_element F = A+B*Q+C*(Q*Q)+D*((Q*Q)*Q);
symbolic_matrix residual = symcomponents(dQ-F);
for (component = 1:4) {
    assert(symzero(residual(component)) == "proved");
}
\end{StudioCode}
All four residual components return \code{"proved"}.
The complete script also verifies the prescribed initial value and
$Q(2\pi)=Q(0)$. The identities $h=1/(2X-7)$ and
$\sin t=X+Y-3$ show that a return to $Q(0)$ requires $h=3$,
$\sin t=0$ and hence $\cos t=1$. Thus $2\pi$ is the least positive period.

\begin{figure}[!htbp]
\centering
\includegraphics[width=0.96\linewidth]{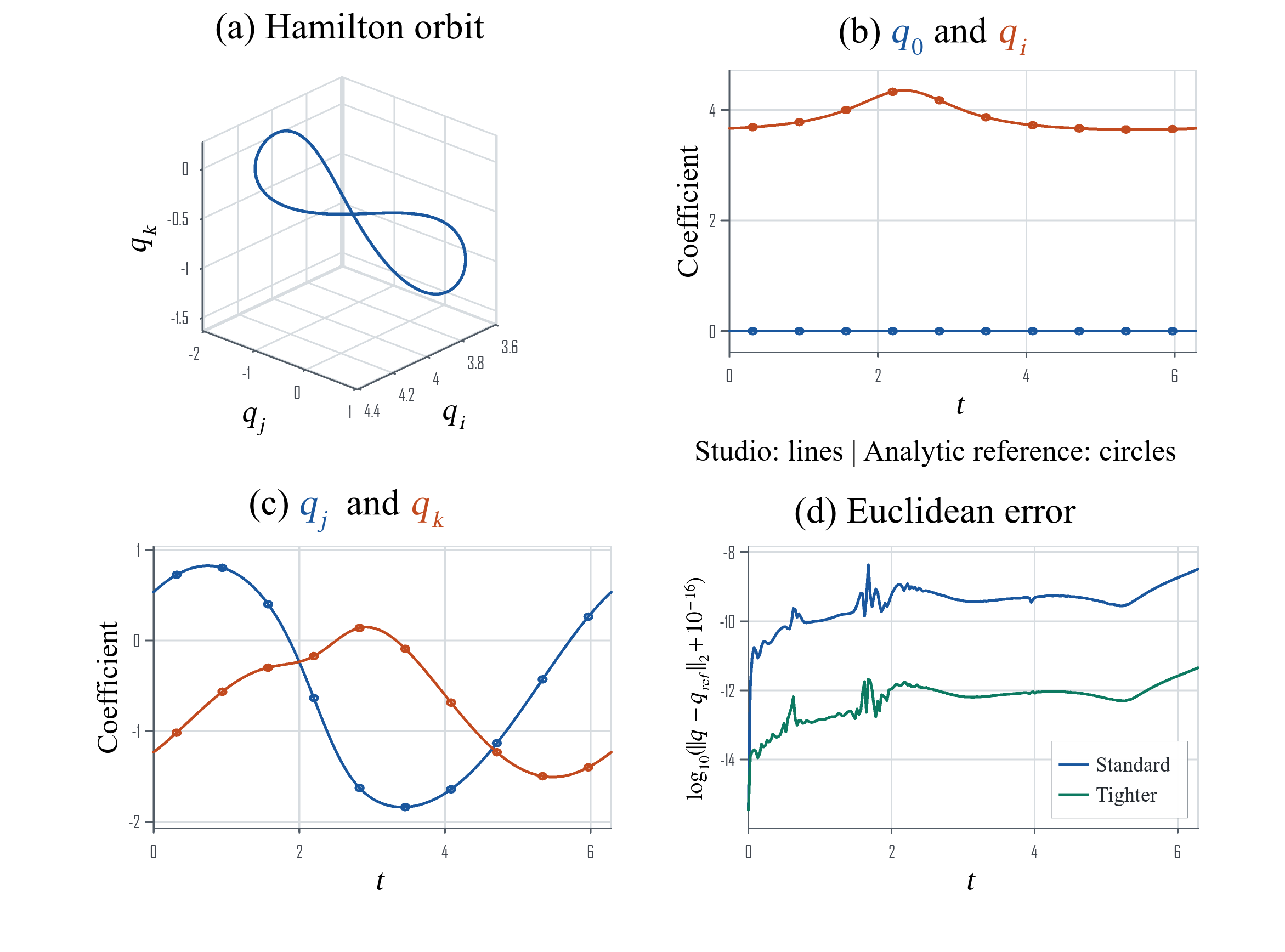}
\caption{Trigonometric solution of the quaternion cubic over one period.
(a) The orbit in $(q_i,q_j,q_k)$.
(b,c) Lines give the tighter Studio solution and open circles mark the
analytic solution at selected times. (d) The Euclidean error of the four
components for each tolerance setting. A constant $10^{-16}$ is added to the error
for the logarithmic display.}
\label{fig:qbench-trig}
\end{figure}

Although all four coefficients have nonzero real parts, this particular
solution stays in the imaginary subspace spanned by $i,j,k$. Its period
is $T=2\pi$. Studio requests 241 equally spaced output times over that
period and chooses its internal step sizes adaptively. The setting
\code{"erk"} selects an explicit Runge--Kutta method, which evaluates the right-hand
side at successive stages of a time step. The two tolerances
control its relative and absolute local error estimates. The first run uses
\begin{StudioCode}
real period = 2.0*acos(-1.0);
matrix report_times = transpose(linspace(0.0,period,241));
real run_rtol = 1e-9;
real run_atol = 1e-11;
solution first_run = odesolve(cubic, q=initial, A=A, B=B, C=C, D=D,
    t0=0.0, t1=period, output_times=report_times,
    method="erk", rtol=run_rtol, atol=run_atol);
\end{StudioCode}
A second run uses relative and absolute tolerances $10^{-12}$ and
$10^{-14}$ at the same output times. Figure~\ref{fig:qbench-trig}
compares its four components with the trigonometric solution given in
\eqref{eq:qbench-trig-exact}. The largest observed $|q_0|$ falls
from $9.56\times10^{-10}$ to $1.29\times10^{-12}$.

The exact identity checks verify the reference solution;
the following errors measure the accuracy of the numerical integrations.

Table~\ref{tab:qbench-errors} compares two errors. At time $t_n$ let
$e_n=\lVert q_{\rm Studio}(t_n)-q_{\rm ref}(t_n)\rVert_2$, where the
norm is the Euclidean norm of the four real components. The maximum
$E=\max_n e_n$ measures agreement along the sampled trajectory.
The return error $C_T=\lVert q_{\rm Studio}(T)-q(0)\rVert_2$
measures how closely the final state returns to the initial one.
Both runs end at the exact period $T=2\pi$.

\begin{table}[htbp]
\centering\small
\caption{Measured errors for the trigonometric cubic at
241 output times over one period. The tolerance pairs are (relative, absolute).}
\label{tab:qbench-errors}
\begin{tabular}{@{}lcccc@{}}
\toprule
& \multicolumn{2}{c}{Standard $(10^{-9},10^{-11})$}
& \multicolumn{2}{c}{Tighter $(10^{-12},10^{-14})$}\\
\cmidrule(lr){2-3}\cmidrule(l){4-5}
Equation & $E$ & $C_T$ & $E$ & $C_T$\\
\midrule
Trigonometric cubic & $4.25\times10^{-9}$ & $3.21\times10^{-9}$ &
 $4.50\times10^{-12}$ & $4.50\times10^{-12}$\\
\bottomrule
\end{tabular}
\end{table}

The accompanying \code{quaternion-ode} project provides
two further examples: a quaternion cubic with a periodic elliptic
solution and a nonlinear equation involving the quaternion sine
function. Both use the same algebra declaration and native ODE
interface. Their mathematical descriptions, figures, reference
calculations and symbolic verification scripts are included in
the repository.

\FloatBarrier
\subsection{The direction of motion expressed using octonions}\label{sec:octonion-ode}

\begin{figure}[!htbp]
\centering
\includegraphics[width=0.82\linewidth]{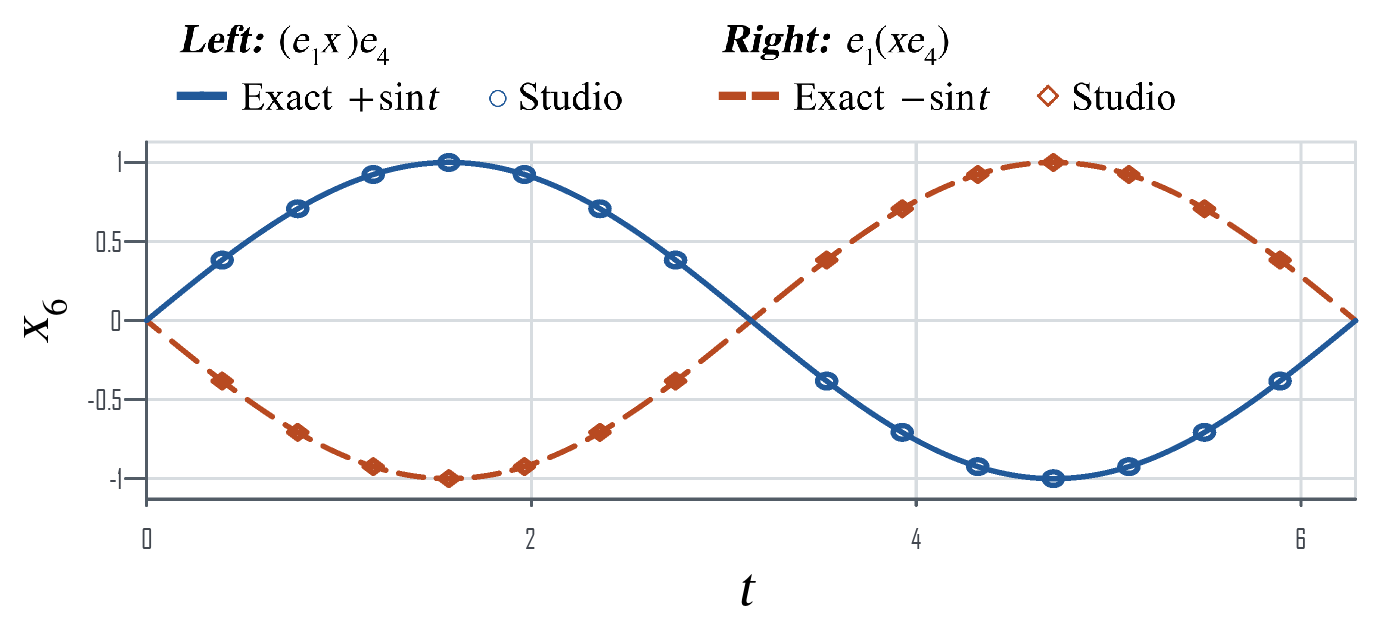}
\caption{Octonion solutions in~\eqref{eq:oct}. Lines show the exact
$e_6$ coordinates $\sin t$ and $-\sin t$. Circles and diamonds show
sampled Studio values for $(e_1x)e_4$ and $e_1(xe_4)$, respectively,
with relative tolerance $10^{-12}$ and absolute tolerance $10^{-14}$.}
\label{fig:oct}
\end{figure}

Studio constructs the octonions $\mathbb O$ from $\mathbb H$ by the Cayley--Dickson doubling following Baez~\cite{baez}: $\mathbb O=\mathbb H\oplus\mathbb H$ has multiplication
\[
 (a,b)(c,d)=(ac-d\bar b, \bar a d+cb),\quad a,b,c,d\in\mathbb H,
\]
and basis
\[
 e_0=(1,0), e_1=(i,0), e_2=(j,0), e_3=(k,0),
 e_4=(0,1), e_5=(0,i),\ e_6=(0,j),e_7=(0,k).
\]
In this basis $(e_1e_3)e_4=e_6$ and $e_1(e_3e_4)=-e_6$. Define the real linear maps $D_1,D_2\colon\mathbb O\to\mathbb O$ by
\[
 D_1(x)=(e_1x)e_4,\quad D_2(x)=e_1(xe_4).
\]
Then
\[
 D_1(e_3)=e_6,\quad D_1(e_6)=-e_3,\qquad D_2(e_3)=-e_6,\quad D_2(e_6)=e_3 .
\]
In particular, both maps leave the plane spanned by $e_3$ and $e_6$ invariant. With $x(0)=e_3$, the differential equations $\dot x=D_1(x)$ and $\dot x=D_2(x)$ have the exact solutions
\begin{equation}\label{eq:oct}
 \begin{aligned}
 \dot x=(e_1x)e_4 &\quad\Longrightarrow\quad x(t)=e_3\cos t+e_6\sin t,\\
 \dot x=e_1(xe_4) &\quad\Longrightarrow\quad x(t)=e_3\cos t-e_6\sin t .
 \end{aligned}
\end{equation}
Both solutions trace the same circle in this plane, in opposite directions. The sign of the $e_6$ coordinate distinguishes the two equations for every $t\in(0,\pi)$ (Figure~\ref{fig:oct}).

The \path{octonion-ode} project defines both equations as follows.
\begin{StudioCode}
algebra O = builtin_algebra("octonion");
element<O> initial = O.e3;
native ode left_grouped(t, element<O> x) {
    x' = (O.e1 * x) * O.e4;
}
native ode right_grouped(t, element<O> x) {
    x' = O.e1 * (x * O.e4);
}
\end{StudioCode}
Both runs use \code{odesolve} with \code{method="erk"} and 241 equally
spaced output times on $[0,2\pi]$, using the two tolerance pairs from
Section~\ref{sec:quaternion-odes}. For each bracketing, the maximum
Euclidean error over all eight real components decreases from
$2.88\times10^{-9}$ to $2.84\times10^{-12}$ with the tighter tolerances.
At $t=\pi/2$ the computed $e_6$ coordinates are
$\pm0.999999999999413$, respectively. This signed comparison distinguishes
the trajectories even though both return to $e_3$ after one period.

\FloatBarrier

\section{Algebra-valued partial differential equations}\label{sec:pde}
Let $\mathcal A$ be a real algebra. Let $\Omega\subset\mathbb R^n$ be a
spatial domain and $T>0$. In this section the unknown is a map
$u\colon\Omega\times[0,T]\to\mathcal A$, and the differential equation is
formulated in terms of the multiplication of $\mathcal A$.

We consider the propagation of polarised waves in a dielectric in one
and two spatial dimensions, using the Clifford algebra
$\mathcal A=\mathrm{Cl}(3,0)$.

\subsection{Maxwell waves in \texorpdfstring{$\mathrm{Cl}(3,0)$}{Cl(3,0)}}\label{sec:clifford-wave}
Let $\mathcal A=\mathrm{Cl}(3,0)$ be the Euclidean Clifford algebra.
The generators of $\mathrm{Cl}(3,0)$ satisfy $e_a^2=1$ and
$e_a e_b=-e_b e_a$ for all $a\ne b$, with $a,b\in\{1,2,3\}$.
Studio uses the ordered basis
\[
 1,e_1,e_2,e_{12},e_3,e_{13},e_{23},e_{123}
\]
of $\mathcal A$, where $e_{ab}=e_ae_b$ and $e_{123}=e_1e_2e_3$.
The vectors are the elements of the span of $e_1,e_2,e_3$.
Any vector $\boldsymbol E=\sum_a E_a e_a$ satisfies
$\boldsymbol E^2=\sum_a E_a^2=|\boldsymbol E|^2$.
The built-in algebra orders these basis products in increasing order of their binary masks:
bit $a-1$ records the presence of $e_a$. This fixes their coefficient
indices; ordering the same basis by grade (the number of generators) would leave the multiplication
law unchanged. In Studio the algebra is declared by
\begin{StudioCode}
algebra C = builtin_algebra("clifford", options(p=3, q=0));
\end{StudioCode}

We use the source-free Maxwell--Kerr model for a homogeneous, isotropic,
nonmagnetic dielectric with a lossless, instantaneous cubic response
\cite[Sec.~1]{wave-areg}. The electric field $\boldsymbol E$, magnetic
field strength $\boldsymbol H$ and electric displacement $\boldsymbol D$
satisfy
\begin{equation}\label{eq:wave-maxwell}
\begin{aligned}
 \partial_t\boldsymbol D&=\nabla\times\boldsymbol H,
 &\mu_0\partial_t\boldsymbol H&=-\nabla\times\boldsymbol E,\\
 \boldsymbol D&=\varepsilon_0
       \bigl(\varepsilon_r+\chi^{(3)}|\boldsymbol E|^2\bigr)\boldsymbol E.
\end{aligned}
\end{equation}
Here $\varepsilon_0$ and $\mu_0$ are the vacuum permittivity and
permeability, $\varepsilon_r>0$ is the linear relative permittivity, and
$\chi^{(3)}\geq0$ is the cubic susceptibility in this real time-domain
material law. The initial fields satisfy
$\nabla\cdot\boldsymbol D=\nabla\cdot\boldsymbol H=0$; these constraints
are preserved by the continuous equations.

To express the same model in $\mathrm{Cl}(3,0)$, set $I=e_{123}$, so
$I^2=-1$, and $\nabla=\sum_{a=1}^3 e_a\partial_{s_a}$.
For a vector field $\boldsymbol V=\sum_a V_a e_a$, define
\[
 \nabla\wedge\boldsymbol V
 =\sum_{a<b}e_{ab}\bigl(\partial_{s_a}V_b-\partial_{s_b}V_a\bigr).
\]
Then $\nabla\times\boldsymbol V=-I(\nabla\wedge\boldsymbol V)$, and
\eqref{eq:wave-maxwell} becomes
\begin{equation}\label{eq:wave-clifford}
\begin{aligned}
 \partial_t\boldsymbol D&=-I(\nabla\wedge\boldsymbol H),\\
 \mu_0\partial_t\boldsymbol H&=I(\nabla\wedge\boldsymbol E),\\
 \boldsymbol D&=\varepsilon_0\bigl(
    \varepsilon_r\boldsymbol E+
    \chi^{(3)}(\boldsymbol E\boldsymbol E)\boldsymbol E\bigr).
\end{aligned}
\end{equation}
Thus Clifford multiplication supplies both the curl orientation and the
cubic material term. We solve the following one- and two-dimensional
reductions of this established model.

\subsubsection{The one-dimensional model}\label{sec:wave-1d}
Consider propagation along $e_3$ on a periodic interval of length $L$,
with electric field $E_1e_1$, displacement $D_1e_1$ and magnetic field
$H_2e_2$. Let $\varepsilon=\varepsilon_0\varepsilon_r$ and write
$x=s/L$ and $\tau=v_0t/L$, where
$v_0=(\mu_0\varepsilon)^{-1/2}=c_0/\sqrt{\varepsilon_r}$ is the wave
speed in the linear dielectric and $c_0=(\mu_0\varepsilon_0)^{-1/2}$
is the vacuum speed of light. Let $E_*$ be the electric-field scale
and $Z=(\mu_0/\varepsilon)^{1/2}$ the impedance. Define
$u=E_1/E_*$, $h=ZH_2/E_*$ and $d=D_1/(\varepsilon E_*)$.
The normalised Maxwell equations are
\begin{equation}\label{eq:wave-1d-main}
 \partial_\tau d+\partial_x h=0,\qquad
 \partial_\tau h+\partial_x u=0,\qquad d=u+\rho u^3,
\end{equation}
where $\rho=\chi^{(3)}E_*^2/\varepsilon_r$ is the dimensionless Kerr
coefficient. For the numerical benchmarks, we use the reference scales
$L=1$\,m and $E_*=10^8$\,V/m, with $\varepsilon_r=2.25$.
The nonlinear coefficient is chosen to make steepening visible during
the computation; these settings do not represent a particular material.
Appendix~\ref{app:wave-one} gives the analytical reference solutions and
their verification.

With $J=e_1e_2$, the identities $Je_2=e_1$ and $Je_1=-e_2$ express
\eqref{eq:wave-1d-main} directly in terms of the Clifford fields
$\boldsymbol d=de_1$, $\boldsymbol u=ue_1$ and $\boldsymbol h=he_2$:
\begin{equation}\label{eq:wave-1d-clifford}
\begin{aligned}
 \partial_\tau\boldsymbol d+\partial_x(J\boldsymbol h)&=0,\\
 \partial_\tau\boldsymbol h-\partial_x(J\boldsymbol u)&=0,
 \qquad
 \boldsymbol d=\boldsymbol u+\rho(\boldsymbol u\boldsymbol u)\boldsymbol u.
\end{aligned}
\end{equation}
The native flux function receives the two normalised Clifford fields
\code{D} ($\boldsymbol d$) and \code{H} ($\boldsymbol h$). For
$\rho=0$ it sets \code{E = D}. For $\rho>0$ it inverts the material
law by Newton iteration along the direction of \code{D}, with radial
derivative $1+3\rho u^2$. Once \code{E} has been recovered, the
Clifford products give the outward flux $(nh e_1,nu e_2)$ at a face
with normal $n=\pm1$. The abbreviated function below omits the recovery
of \code{E}; the complete implementation is in the accompanying project.
The solver call uses cell-face positions in \code{faces} and cell averages
of $de_1$ and $he_2$ in \code{initial}.
\begin{StudioCode}
native function [element<C> flux_D, element<C> flux_H] maxwell_flux(real tau, real x, real n, element<C> D, element<C> H, real rho, element<C> J) {
    % Recover E from the nonlinear constitutive relation.
    return n*(J*H), n*(-(J*E));
}

return pdeflux(maxwell_flux, faces, initial, options(times=times, speed=1.0, cfl=cfl, order=2, parameters=options(rho=rho, J=J)));
\end{StudioCode}
The second-order finite-volume scheme combines limited linear
reconstruction, a Rusanov flux and a two-stage Runge--Kutta update.
The Rusanov flux combines the mean of the two physical fluxes with
dissipation proportional to the jump in the state~\cite{rusanov}.
The upper bound on wave speed is one. The time step satisfies the
Courant condition $\Delta\tau/\Delta x\leq0.4$, which bounds the
distance travelled at that speed in one step relative to the cell width.

Both waves start from $u(x,0)=\sin(2\pi x)$. Choosing
$h(x,0)=G(u(x,0))$, with $G(0)=0$ and $G'(u)=\sqrt{1+3\rho u^2}$,
selects a right-going wave. For $\rho=0$ the profile translates at unit
speed. For comparison, the tabulated optical values for fused silica,
$\chi^{(3)}\simeq2.5\times10^{-22}\,\mathrm{m^2/V^2}$ and refractive index
$n_0\simeq1.47$~\cite{reshef-boyd}, give $\rho\simeq1.2\times10^{-6}$ at
the same field scale $E_*$, using $\varepsilon_r=n_0^2$.
We choose $\rho=0.5$ for the numerical example so that steepening is
visible within one linear transit of the periodic interval.
At $|u|=1$ the cubic contribution to the displacement is half the linear
contribution. The wave speed $1/G'(u)$ consequently ranges from $1$ at
the zeros to $1/\sqrt{2.5}$ at the extrema. We compare the waves at
$t=1.5723$\,ns, $80\%$ of the first characteristic crossing time of the
Kerr wave. For the reference solution we numerically average the exact
displacement in each cell before inverting the material law, as for the
numerical solution.

\begin{figure}[!htbp]
\centering
\includegraphics[width=\linewidth]{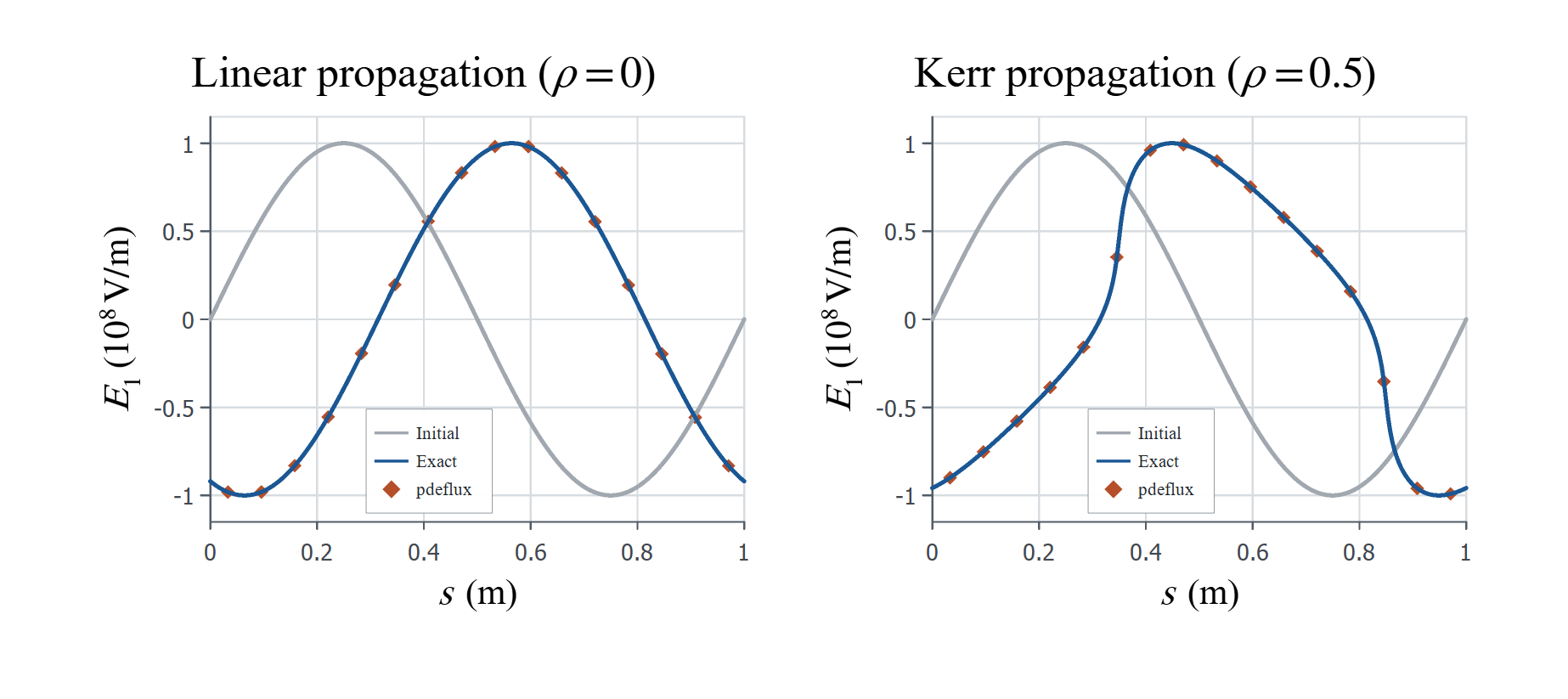}
\caption{Electric field $E_1(s,t)$ on the periodic interval for
$\rho=0$ (left) and $\rho=0.5$ (right). The grey line shows the initial
profile. At $t=1.5723$\,ns the blue line shows the reference field
recovered from cell averages of the exact displacement, and the diamonds
show the field recovered from numerical averages at selected cell centres.}
\label{fig:wave-1d}
\end{figure}

In Figure~\ref{fig:wave-1d} the linear profile retains its sinusoidal shape,
while low-amplitude parts of the Kerr wave advance faster than the extrema,
steepening one side of each lobe.
The mean absolute errors in $u$ on $256$ cells are $1.70\times10^{-4}$ for
the linear wave and $7.03\times10^{-4}$ for the Kerr wave. Doubling the grid
from $128$ to $256$ cells gives observed orders $2.01$ and $1.64$, respectively.
These are estimates from this pair of resolutions.

\subsubsection{The two-dimensional model}\label{sec:wave-2d}
We retain $\mathrm{Cl}(3,0)$ and the same ordered basis, but now allow
the fields to vary in two spatial directions. On the periodic square,
write $x=s_1/L$, $y=s_2/L$ and retain the same field and time scales.
We use the transverse magnetic configuration: the normalised electric
field $\boldsymbol u=u_1e_1+u_2e_2$ lies in the plane and the magnetic
field $he_3$ is perpendicular to it. The components of the electric
displacement $\boldsymbol d=d_1e_1+d_2e_2$ satisfy the planar
Maxwell--Kerr system~\cite[Eq.~1.7]{wave-areg}, in our normalisation,
\begin{equation}\label{eq:wave-2d-main}
\begin{aligned}
 \partial_\tau d_1 &= \partial_y h,\\
 \partial_\tau d_2 &= -\partial_x h,\\
 \partial_\tau h   &= \partial_y u_1-\partial_x u_2,
\end{aligned}
\qquad
 \boldsymbol d=\bigl[1+\rho(u_1^2+u_2^2)\bigr]\boldsymbol u.
\end{equation}
The planar callback takes a Clifford vector $\boldsymbol d$ and a real
magnetic amplitude $h$. For a face normal $\boldsymbol n=n_1e_1+n_2e_2$,
right multiplication by $J$ gives the tangent
$\boldsymbol nJ=-n_2e_1+n_1e_2$. The outward flux is therefore
$(h\boldsymbol nJ,\boldsymbol u\cdot(\boldsymbol nJ))$.
For $\rho>0$ the callback recovers $\boldsymbol u$ by inverting
$|\boldsymbol d|=|\boldsymbol u|+\rho|\boldsymbol u|^3$ along
$\boldsymbol d$. The planar form of \code{pdeflux} takes both face
grids and updates both directions in a single time step with
$\Delta\tau(1/\Delta x+1/\Delta y)\leq0.4$.

The linear test starts from $\boldsymbol u=0$ and
$h=\cos(2\pi x)\cos(2\pi y)$. This standing wave has dimensionless
period $T=1/\sqrt{2}$ and an exact solution that depends on both
spatial coordinates (Appendix~\ref{app:wave-plane}). We sample it at
$\tau=T/8$, when both electric and magnetic fields have nonzero amplitudes.

\begin{figure}[!htbp]
\centering
\includegraphics[width=0.83\linewidth]{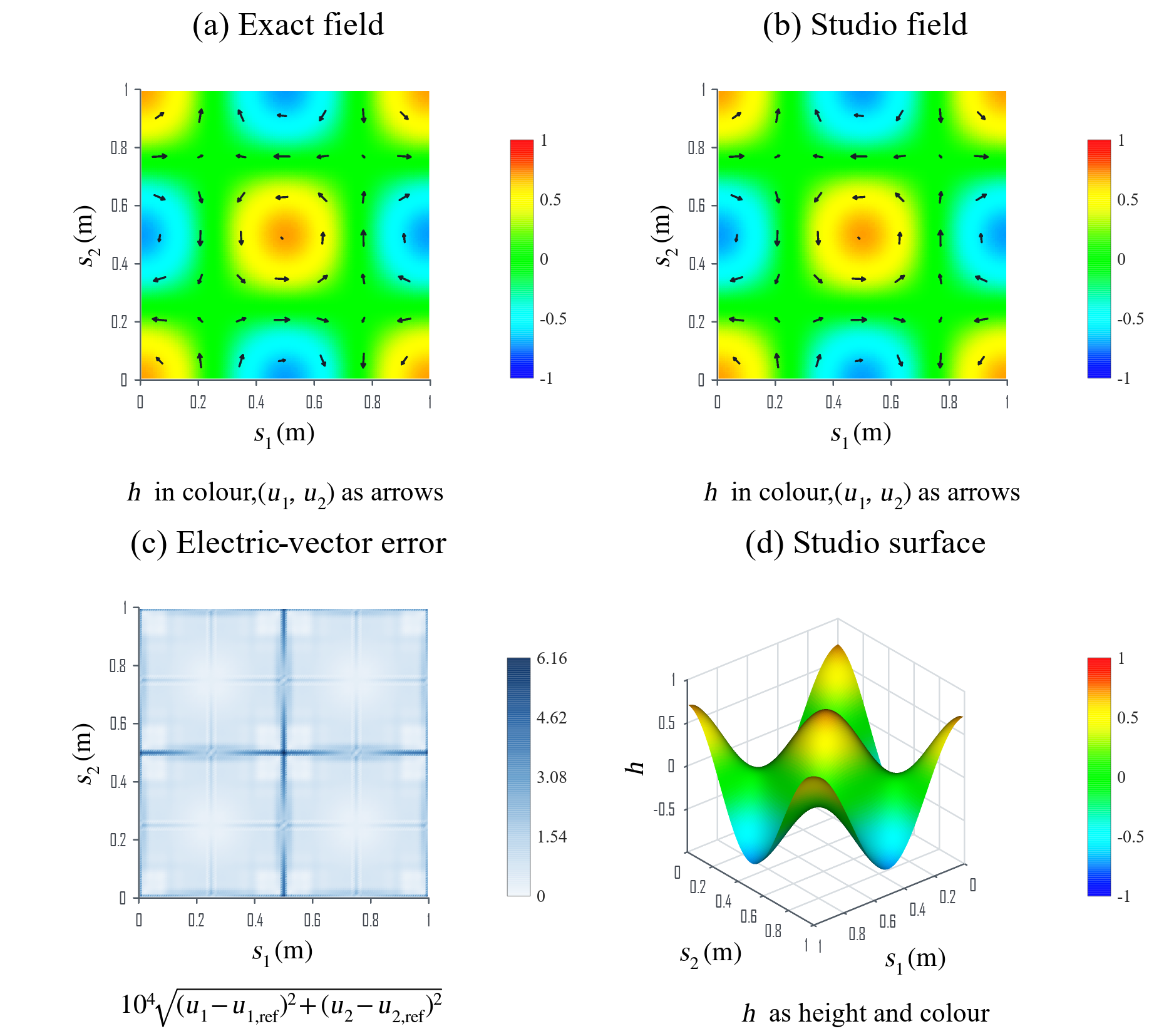}
\caption{Planar standing wave at $\tau=T/8$ ($t=0.44225$\,ns).
Panels (a) and (b) show the analytical cell averages and the Studio
solution on $128\times128$ cells. Colour gives $h$ and arrows give
$(u_1,u_2)$ on the same scale in both panels. Panel (c) shows the
Euclidean electric-field error in units of $10^{-4}$. Panel (d) shows
the computed $h$ from (b) as a surface above the same square.}
\label{fig:wave-2d}
\end{figure}

Figure~\ref{fig:wave-2d} compares the computed and analytical cell
averages. On $128\times128$ cells the maximum Euclidean error in
$\boldsymbol u$ is $6.16\times10^{-4}$ and the maximum absolute
error in $h$ is $3.52\times10^{-4}$.

For the Kerr test, take $\rho=0.5$ and
$\boldsymbol u=U(x+y,\tau)(-e_1+e_2)/\sqrt{2}$, with initial
$U(q,0)=\sin(2\pi q)$ and $h=G(U)$. This is a wave depending on the
single diagonal coordinate $q=x+y$ on a two-dimensional domain.
Both directional fluxes contribute, while this single phase supplies a
characteristic reference through~\eqref{eq:wave-app-diagonal}.
At $80\%$ of the first crossing time ($t=1.1118$\,ns), the mean absolute
error in each recovered electric component falls from $1.21\times10^{-2}$
on $32^2$ cells to $4.79\times10^{-3}$ on $64^2$ and
$1.62\times10^{-3}$ on $128^2$.

\FloatBarrier

\section{Conclusion}\label{sec:conclusion}
Pentarnion Studio brings exact algebraic calculations, symbolic differentiation
and numerical simulation into one scientific programming environment. A declared
algebra supplies the multiplication law used to interpret expressions, derive
coordinate equations and Jacobians, and compile supported models to native
C++20 functions. The same basis also gives meaning to the coefficients returned
by the solvers and displayed in figures. Built-in algebras and user-defined
multiplication tables can therefore be used within a common workflow.

The examples provide complementary checks on this implementation. Exact
multiplication solves and analytical trajectories test algebraic and numerical
results, while exact Jacobians and spatial refinement examine derivatives
and PDE calculations. Quaternion rotations and Clifford electromagnetic waves
illustrate established applications. The octonion example shows
that preserving the grouping of products is essential to the model:
changing a grouping can reverse a trajectory.

The present validation covers the stated algebra definitions, solver interfaces
and benchmark problems. Further work can extend the range of validated models
and compare computational costs across algebra dimensions, multiplication
tables and spatial resolutions. The implementation and accompanying example projects provide a basis for
such studies.

\section*{Compliance with ethical standards}

\subsection*{Funding sources}
N/A

\subsection*{Disclosure of potential conflicts of interest} The authors have no relevant financial or non-financial interests to disclose.

\subsection*{Declaration of generative AI and AI-assisted technologies}

The results are our own. ChatGPT (OpenAI) was used to assist with proofreading and improving the clarity of the text. Codex (OpenAI) was used to assist with code development. The authors take full responsibility for the content of the paper. We support the Leiden Declaration on Artificial
Intelligence and Mathematics.

\FloatBarrier
\appendix

\section{Analytical reference solutions for Maxwell--Kerr waves}\label{app:wave}
We use the dimensionless variables and Maxwell--Kerr systems stated in
Section~\ref{sec:clifford-wave}. The following reference fields specify
the initial data and allow the Studio solutions to be checked independently.
The nonlinear travelling wave uses the implicit construction of
Pototschnig et al.~\cite[Appendix, Eqs.~45--46]{wave-pototschnig},
specialised here to a positive Kerr coefficient and a periodic sinusoidal
profile. Short substitutions verify this specialisation and the planar
examples.

\subsection{One-dimensional propagation}\label{app:wave-one}
On the periodic unit interval let $F(x)=\sin(2\pi x)$. For $\rho=0$,
the initial data $u(x,0)=h(x,0)=F(x)$ give
\begin{equation}\label{eq:wave-app-1d-linear}
 u(x,\tau)=h(x,\tau)=\sin\!\bigl(2\pi(x-\tau)\bigr),\qquad d=u.
\end{equation}
Direct differentiation verifies both equations in~\eqref{eq:wave-1d-main}.

For $\rho>0$, define
\[
 G(u)=\int_0^u\sqrt{1+3\rho z^2}\,\mathrm dz,
 \qquad c(u)=\frac{1}{\sqrt{1+3\rho u^2}},
\]
and choose $h(x,0)=G(F(x))$. The exact implicit solution is
\begin{equation}\label{eq:wave-app-1d-kerr}
\begin{aligned}
 x&=\xi+\tau c(F(\xi)),\\
 u(x,\tau)&=F(\xi),\qquad
 h(x,\tau)=G(u(x,\tau)),\qquad d(x,\tau)=u(x,\tau)+\rho u(x,\tau)^3.
\end{aligned}
\end{equation}
Indeed, $G'(u)^2=1+3\rho u^2$, so substituting $h=G(u)$ and
$d=u+\rho u^3$ into~\eqref{eq:wave-1d-main} reduces both equations to
$u_\tau+c(u)u_x=0$. The value of $u$ is constant along the characteristic
starting at $\xi$, which gives~\eqref{eq:wave-app-1d-kerr} and the
prescribed initial data.

This solution remains smooth while
$\partial x/\partial\xi=1+\tau c'(F(\xi))F'(\xi)>0$.
For the sinusoidal profile and $\rho>0$, the first characteristic
crossing occurs at
\begin{equation}\label{eq:wave-app-crossing}
 \tau_*=-\frac{1}{\displaystyle
       \min_{\xi\in[0,1]}\bigl[c'(F(\xi))F'(\xi)\bigr]}.
\end{equation}
The minimum is negative. For $0\leq\tau<\tau_*$, the characteristic map
on the real line, with $F$ extended periodically, is strictly increasing,
and each $x$ has a unique unwrapped starting point $\xi$. The nonlinear benchmark uses
$\rho=0.5$ and stops at $0.8\tau_*$.

\subsection{Planar propagation}\label{app:wave-plane}
\textbf{Linear standing wave.}
On the periodic unit square take $\rho=0$, $k=2\pi$ and
$\omega=\sqrt{2}\,k$. The initial fields
$\boldsymbol u=0$ and $h=\cos(kx)\cos(ky)$ give
\begin{equation}\label{eq:wave-app-standing}
\begin{aligned}
 h   &= \cos(kx)\cos(ky)\cos(\omega\tau),\\
 u_1 &=-\tfrac{1}{\sqrt{2}}\cos(kx)\sin(ky)\sin(\omega\tau),\\
 u_2 &= \phantom{-}\tfrac{1}{\sqrt{2}}\sin(kx)\cos(ky)\sin(\omega\tau).
\end{aligned}
\end{equation}
Direct differentiation, using $\omega^2=2k^2$, verifies all three
equations in~\eqref{eq:wave-2d-main} and the initial data.
The electric field has zero divergence and the dimensionless period is
$2\pi/\omega=1/\sqrt{2}$.

\textbf{Nonlinear diagonal wave.}
Let $q=x+y$, $\boldsymbol m=(-e_1+e_2)/\sqrt{2}$, and set
$\boldsymbol u=U(q,\tau)\boldsymbol m$,
$\boldsymbol d=(U+\rho U^3)\boldsymbol m$ and $h=G(U)$.
Substitution into~\eqref{eq:wave-2d-main} gives
\[
 (1+3\rho U^2)U_\tau+\sqrt{2}\,G'(U)U_q=0,
 \qquad G'(U)U_\tau+\sqrt{2}\,U_q=0.
\]
Both equations reduce to $U_\tau+\sqrt{2}\,c(U)U_q=0$.
For $U(q,0)=F(q)=\sin(2\pi q)$, the exact solution therefore satisfies
\begin{equation}\label{eq:wave-app-diagonal}
 U(q,\tau)=F(\xi),\qquad q=\xi+\sqrt{2}\,\tau c(F(\xi)).
\end{equation}
The displacement has zero divergence because
$\boldsymbol m\cdot(e_1+e_2)=0$.
The characteristic map first loses invertibility at $\tau_*/\sqrt{2}$,
with $\tau_*$ from~\eqref{eq:wave-app-crossing}; the planar benchmark
stops at $80\%$ of this time.

For comparison with the finite-volume solutions, the projects evaluate
cell averages of the reference displacement and magnetic field.
The linear averages are analytical, while the nonlinear averages use
scalar root finding for $\xi$ and numerical quadrature.
In the nonlinear tests the electric reference is recovered by inverting
the material law at the averaged displacement. This is the same quantity
recovered from the numerical cell averages and is generally different
from the cell average of the electric field itself.

\section*{Code availability}
\begingroup
\definecolor{availabilityblue}{HTML}{245E91}
\hypersetup{urlcolor=availabilityblue}
\setlength{\emergencystretch}{3em}
Pentarnion Studio, including its source code, is available at
\url{https://github.com/poshtkohi/pentarnion-studio}.
Windows installers are available from GitHub Releases or through the project
website, \url{https://www.pentarnion.com}.
Linux users can build Studio from source by following the repository's
build instructions.

The projects accompanying this paper are available at
\url{https://github.com/poshtkohi/pentarnion-studio/tree/main/publications/studio}.
Their README identifies the project for each example and provides instructions
for running the scripts in Studio, including the requirements for
generating figures and movies. To identify the version of the examples used,
users should record the project commit and any changes to the numerical settings.
\par\endgroup

\end{document}